\documentclass[twocolumn, amsmath,amssymb, aps]{revtex4-2}

\usepackage{graphicx}
\usepackage{dcolumn}
\usepackage{bm}
\usepackage{array}
\usepackage{comment}
\usepackage{todonotes}
\usepackage[percent]{overpic}
\usepackage{tikz}
\usetikzlibrary{arrows.meta, positioning, fit, backgrounds}
\usepackage{url}
\usepackage{xcolor}
\usepackage[dvipsnames]{xcolor}
\definecolor{darkblue}{rgb}{0,0,0.6}
\usepackage[colorlinks,linkcolor=darkblue,citecolor=darkblue,urlcolor=darkblue]{hyperref}

\begin{document}

\title{Accelerating Equilibration: Parallel prefetching for particle-swap Monte Carlo simulations on GPUs}

\date{\today}
\author{Linnea Heitmeier}
\email{heitmeier@ruc.dk}
\affiliation{``Glass and Time'', IMFUFA, Department of Science and Environment, Roskilde University, Postbox 260, DK-4000 Roskilde, Denmark}
 \affiliation{Institute of Frontier Materials on Earth and in Space, German Aerospace Center, Cologne, Germany}
\author{Maria Eleonora Testi}
\affiliation{Dipartimento di Fisica, Università di Trieste, Via A. Valerio 2, 34127, Trieste, Italy}
\author{Lily Lenton}
\affiliation{School of Engineering, University of Warwick, Coventry, CV4 7AL, UK}
\author{Camille Scalliet}
\affiliation{Laboratoire de Physique de l’Ecole normale superieure, ENS, Université PSL,
CNRS, Sorbonne Université, Université de Paris, F-75005 Paris, France}
\author{Thomas B. Schrøder}
 \email{tbs@ruc.dk}
\affiliation{``Glass and Time'', IMFUFA, Department of Science and Environment, Roskilde University, Postbox 260, DK-4000 Roskilde}

\begin{abstract} 

In suitably designed models, particle-swap Monte Carlo (MC), in which particles exchange identities, equilibrates supercooled liquids far below the temperatures accessible to molecular dynamics (MD) or standard MC. Yet, swap MC is intrinsically sequential, and in few-component models its acceptance rate may drop to about $10^{-5}$. Most computational effort is thus spent on rejected moves. We exploit this by adapting pre-fetching to hybrid swap MC/MD simulations on graphic processing units (GPUs). Many trial swaps are evaluated simultaneously, and the serial Markov chain is reconstructed exactly by retaining the first trial that would have been accepted, leaving the sampled equilibrium distribution unchanged. We implement the method in the open-source package \texttt{gamdpy}, and benchmark its validity and performance against previous serial implementations. For a few-component model characterized by low acceptance rates, we obtain speedups of about $400$ with respect to the best serial CPU implementation, and about $10^3$ with respect to the standard LAMMPS \texttt{atom/swap} fix. Pre-fetching could thus broaden the applicability of particle-swap MC methods to models characterized by low acceptance rates. \\

\noindent \textbf{Keywords:} MD simulations, particle-swap Monte Carlo, low-acceptance-rate Monte Carlo, glass-forming systems 
\end{abstract}

\maketitle

\section{Introduction}
\label{sec:intro}

\begin{figure*}[t!]
    \centering
    \begin{tikzpicture}[scale=1.0, 
    x=2.4cm, y=-1.6cm,
    thread/.style={font=\small},
    state/.style={circle, draw, thick, minimum size=9mm, font=\footnotesize, inner sep=0pt},
    accepted/.style={state, fill=green!25, draw=green!50!black},
    rejected/.style={state, fill=red!15, draw=red!60!black},
    kept/.style={state, fill=green!40, draw=green!60!black, line width=1pt},
    arr/.style={-{Latex[length=2mm]}, thick, draw=gray!70},
    keptarr/.style={-{Latex[length=2.5mm]}, ultra thick, draw=green!50!black},
    batchline/.style={dashed, gray!60},
]
 
\foreach \t/\label in {1/$t=1$, 2/$t=2$, 3/$t=3$, 4/$t=4$} {
    \node[thread, anchor=south] at (\t,-0.6) {\label};
}
 
\node[anchor=east, font=\small\bfseries] at (0.3,0) {config.\ $\mathbf{x}_0$};
\node[anchor=east, font=\small] at (0.3,1) {trial 1};
\node[anchor=east, font=\small\bfseries] at (0.3,3) {config.\ $\mathbf{x}_1$};
 
\node[kept] (x0) at (2.5,0) {$\mathbf{x}_0$};
 
\node[rejected] (a1) at (1,1) {rej};
\node[rejected] (a2) at (2,1) {rej};
\node[accepted] (a3) at (3,1) {\textbf{acc}};
\node[rejected] (a4) at (4,1) {rej};
 
\foreach \i in {1,2,3,4} {
    \draw[arr] (x0) -- (a\i);
}
 
\node[font=\scriptsize, gray!40!black] at (3,1.55) {$w^*=3$};
 
\node[kept] (x1) at (3,3) {$\mathbf{x}_1$};
\draw[keptarr] (a3) -- (x1);
 
\foreach \i in {1,2} {
    \draw[arr, gray!40] (a\i) to[bend left=15] (x1);
}
 
\draw[batchline] (0.3,1.85) -- (4.6,1.85);
\node[anchor=west, font=\scriptsize\itshape, gray!50!black] at (4.65,1.85) {sync.\ point: rebuild serial chain};
 
\begin{scope}[on background layer]
\node[draw=gray!40, rounded corners, fill=gray!5,
      fit=(a1)(a2)(a3)(a4), inner sep=6pt] {};
\end{scope}
\node[anchor=north, font=\footnotesize\itshape] at (2.5,-1.15)
   {$n=4$ threads attempt independent trial moves in parallel};
 
\node[accepted, minimum size=6mm] (lg1) at (5.6,0.3) {};
\node[anchor=west, font=\scriptsize] at (5.85,0.3) {accepted trial};
\node[rejected, minimum size=6mm] (lg2) at (5.6,0.75) {};
\node[anchor=west, font=\scriptsize] at (5.85,0.75) {rejected trial};
\node[kept, minimum size=6mm] (lg3) at (5.6,1.2) {};
\node[anchor=west, font=\scriptsize] at (5.85,1.2) {kept configuration};
 
\end{tikzpicture}

    \caption{Schematic representation of the idea of parallel pre-fetching, as described in Ref.~\cite{hatch2020parallel}}
    \label{fig:schematic_view_prefetching}
\end{figure*}
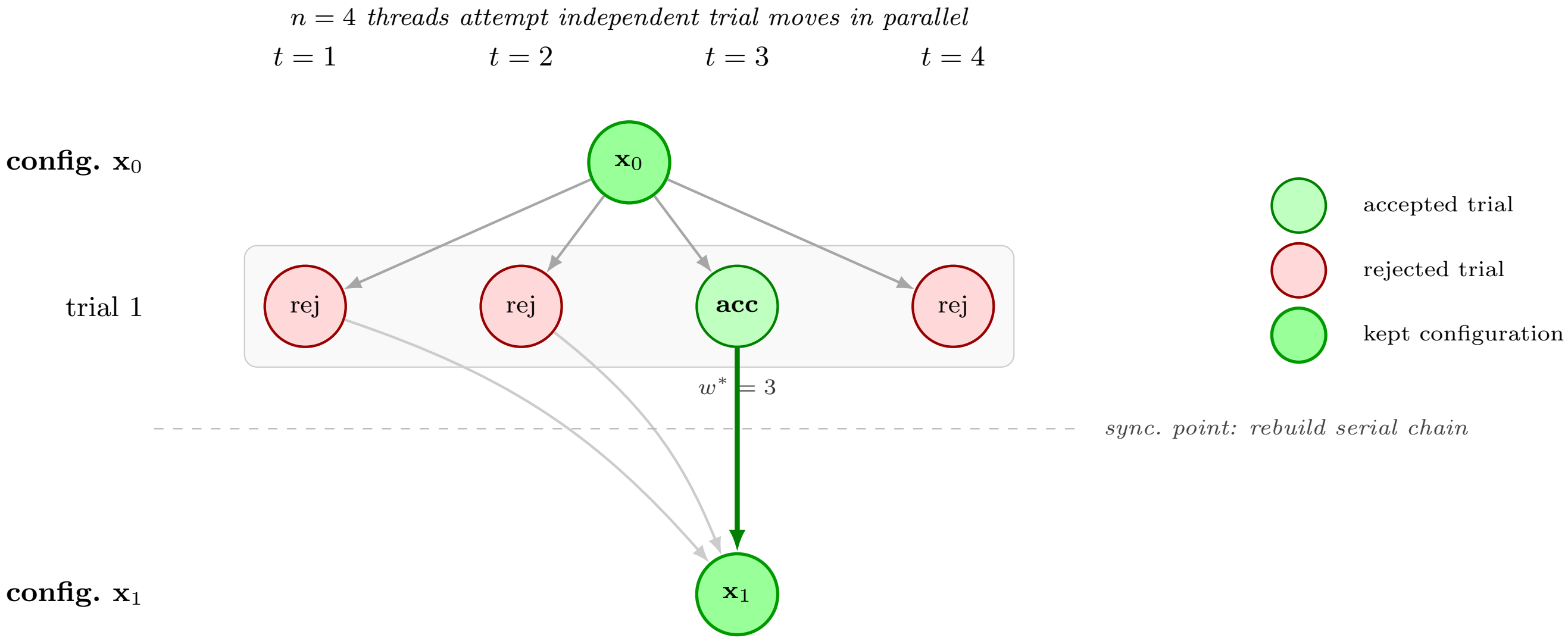

When simple liquids are cooled fast enough to avoid crystallization, their structural relaxation time grows by many orders of magnitude, from hundreds of picoseconds at the onset of glassy dynamics to around 100 s, the conventional definition of the laboratory glass transition temperature $T_g$~\cite{ediger1996supercooled, debenedetti2001supercooled, berthier2011theoretical}. Understanding this dramatic slowdown, which is not accompanied by significant structural changes, remains a theoretical challenge in condensed matter physics. Numerical simulation offers a uniquely detailed, microscopic window onto this process, complementing experiments and theory. Yet, molecular dynamics (MD) simulations integrate the physical equations of motion and are therefore slaved to this slowdown. Even state-of-the-art GPU based MD simulations~\cite{bailey2017rumd} can follow equilibrium dynamics only up to six decades of slowdown~\cite{coslovich2018dynamic}, far from the roughly twelve decades separating the onset of glassy dynamics from $T_g$ in experiments.

Monte Carlo (MC) methods differ in purpose: they aim at sampling equilibrium configurations rather than reproducing physical trajectories. In their simplest form, however, particles are displaced by small random amounts subject to a Metropolis criterion, and this local MC is equivalent to overdamped Brownian dynamics~\cite{kikuchi1991metropolis,sanz2010dynamic}. Accordingly, local MC simulations of glass-formers display the same physical slowdown as MD~\cite{berthier2007monte}, so the time needed to sample equilibrium configurations remains slaved to their long structural relaxation time.

Since MC moves need not be physical, a variety of non-local moves has been proposed, with varying success~\cite{berthier2023modern}. Parallel tempering~\cite{hukushima1996exchange,yamamoto2000replica}, cluster algorithms~\cite{dress1995cluster,liu2004rejection}, event-chain and non-reversible algorithms~\cite{bernard2009event,michel2014generalized,ghimenti2023sampling}, population annealing~\cite{machta2010population} and machine-learned proposals~\cite{galliano2024policy} typically yield gains of at most one or two orders of magnitude for dense glass-formers. Recent work suggests that the most efficient equilibration strategies combine different algorithms~\cite{jung2026numerical}. 

The most successful strategy, so far, has been to complement displacement MC moves with particle-swap ones. They consist in exchanging the identities (sizes or species) of two randomly chosen particles, accepted or rejected with a Metropolis criterion. Introduced long ago~\cite{tsai1978structure}, this strategy was applied to a binary soft-sphere glass-former~\cite{grigera2001fast}. For this model, swap MC accelerates sampling so efficiently, however, that the system readily finds the deepest minimum available, an ordered crystal~\cite{brumer2004numerical}. Moreover, in binary mixtures the two species are so different that swaps are almost always rejected at low temperature. Using many particle types instead both raises the acceptance rate and frustrates local order.

These insights culminated in the work of Berthier \textit{et al.} ~\cite{berthier2016equilibrium,ninarello2017models}, who designed continuously polydisperse models that are robust against crystallization and demixing and in which swap MC accelerates equilibration by up to ten orders of magnitude in three dimensions and forty in two dimensions, giving access to temperatures below the experimental $T_g$. Swap has since become a standard numerical tool to prepare ultrastable computer glasses and analyze their properties: thermodynamic, dynamic, vibrational, mechanical, etc.~\cite{berthier2017configurational,ozawa2018random,parmar2020ultrastable,khomenko2020depletion,scalliet2022thirty}, and its mechanism has been analysed theoretically~\cite{wyart2017does,ikeda2017mean,brito2018theory,szamel2018theory,berthier2019can,gutierrez2019accelerated,kuchler2023understanding}. 

To recover more realistic models with a few particle types, binary metallic glass-formers were ``doped'' with a small fraction of particles of intermediate size, which enable swaps while preventing crystallization~\cite{parmar2020ultrastable,parmar2020stable}. However, acceptance rates become as low as $10^{-5}$ at low temperature. Variants of that ternary model were developed in Refs.~\cite{jung2023predicting,jung2026numerical} in order to increase acceptance. Still, the very low acceptance rates characteristic of few-component models imply that the majority of the computational effort is spent evaluating moves that are mostly rejected. Low acceptance rates thus become a bottleneck at low temperature. 

A further obstacle is parallelization of Monte Carlo algorithms. MD is readily parallelized because the forces on all particles are computed simultaneously, and most MD packages run efficiently on GPUs~\cite{anderson2020hoomd,bailey2017rumd,thompson2022lammps}. The Markov chain underlying MC is sequential. Parallel MC is possible for local moves using domain decomposition or checkerboard schemes~\cite{heffelfinger1996comparison,anderson2013massively,anderson2016scalable,sadigh2012scalable}, but each attempted swap is a single sequential step. Hybrid schemes alternating swap MC with MD blocks~\cite{berthier2019efficient} benefit from parallel MD. In practice, however, the swap moves are executed one at a time, and the overhead of switching between parallel MD and serial MC largely offsets the gain~\cite{berthier2019efficient}. Alternative parallelization strategies such as parallel tempering~\cite{hukushima1996exchange} operate along an orthogonal axis, distributing independent replicas across temperatures rather than accelerating the underlying single-chain dynamics, and therefore do not resolve this bottleneck directly.

Low acceptance rates, however, also open an opportunity. When most proposals are rejected, the configuration rarely changes, so the outcome of many future steps of the sequential Markov chain can be computed in advance, in parallel. This idea, known as pre-fetching, and related multiple-proposal schemes were developed in the statistics and computer-science literature~\cite{brockwell2006parallel,strid2010efficient,calderhead2014general}. Recently, Hatch adapted parallel pre-fetching to MC simulations of a simple Lennard--Jones fluid~\cite{hatch2020parallel}. In the variant best suited to low acceptance rates~\cite{strid2010efficient}, multiple trial moves are generated from the current configuration and evaluated simultaneously on separate processing units. The true serial chain is then reconstructed a posteriori by identifying the first trial, in sequential order, that would have been accepted had the attempts been performed one at a time. All attempts beyond that point are discarded, and the procedure repeats from the resulting configuration (Fig.~\ref{fig:schematic_view_prefetching}). Because rejected attempts require no update to the shared configuration, this scheme leaves the underlying Markov chain, and hence the sampled equilibrium distribution, exactly unchanged: it simply computes many candidate moves speculatively and keeps only those consistent with strictly sequential execution. Pre-fetching is therefore particularly well suited to swap MC at low temperature. With an acceptance probability $p_\mathrm{acc}$, on average $1/p_\mathrm{acc}$ trials are needed before one is accepted, i.e., about $10^5$ for $p_\mathrm{acc}\approx 10^{-5}$. There is thus a large pool of independent work that can be performed concurrently at no cost to correctness.

Here we adapt parallel pre-fetching to the particle-swap moves of hybrid MC/MD simulations of glass-formers, and implement it entirely on graphics processing units (GPUs) in the open-source package \texttt{gamdpy}~\cite{gamdpy}. MD steps and swap rounds are compiled into a single GPU kernel~\cite{lam2015numba,nickolls2008scalable}. Trial swaps are evaluated concurrently, and the serial chain is rebuilt exactly by retaining the first accepted trial, using grid-wide synchronization~\cite{harris2017cooperative} and no communication with the CPU. The very low acceptance rates characteristic of swap moves at low temperature, which make naive parallelization difficult, are precisely what make pre-fetching effective on GPUs: each rejected trial can instead be evaluated by one of thousands of GPU threads running in parallel. To our knowledge, this is the first application of parallel pre-fetching to particle-swap and hybrid MC--MD simulations, and its first implementation running entirely on GPUs for molecular simulation. We apply the method to ternary and polydisperse glass-formers, validate it against LAMMPS and published structural data, and show that its efficiency is controlled by the swap acceptance rate: the lower the acceptance, the larger the gain. For a ternary Lennard-Jones mixture~\cite{parmar2020ultrastable,schroder2026dynamics}, a single GPU yields speedups of up to $10^3$ with respect to the built-in LAMMPS \texttt{fix atom/swap} CPU implementation, and of about $400$ with respect to the hybrid MC--MD CPU implementation of Ref.~\cite{berthier2019efficient}, at the lowest temperatures studied. This substantially extends the range of temperatures and time scales over which swap MC equilibration of glass-forming liquids remains practical, without any change to the sampled equilibrium distribution.

The paper is organized as follows. We first describe the algorithm in section \ref{sec:methods}, and the GPU specific implementation in section \ref{sec:GPU}. In Sec.~\ref{sec:Validation}, we validate the correctness of the implementation. Section \ref{sec:Performance} details the performance of the GPU implementation relative to serial ones. 

\section{The algorithm}
\label{sec:methods}

Our starting point is the hybrid particle-swap Monte Carlo/molecular dynamics scheme presented in Ref.~\cite{flenner2006Hybrid}. The algorithm alternates between blocks of conventional molecular dynamics (MD) with blocks of particle-swap Monte Carlo (MC) moves. Each MD block of duration $t_\mathrm{MD}$ is followed by a block of $N_\mathrm{swap}$ MC swap attempts.

A particle-swap attempt proposes to exchange the type labels $p_i \neq p_j$ of two randomly chosen particles $i,j$. Positions and momenta are unaffected during the attempt, yielding continuous particle trajectories. To ensure sampling of equilibrium configurations, an attempt is accepted with the Metropolis probability
\begin{align}
P_\mathrm{acc}(i \!\leftrightarrow\! j) = \min\left[1,\, e^{-\Delta E_{ij}/T}\right],
\label{eq:metropolis}
\end{align}
where $T$ is the temperature and $\Delta E_{ij}$ is the change in total potential energy $E$ induced by the $i \!\leftrightarrow\! j$ swap. We consider pairwise interaction potentials, so only pairs involving $i$ or $j$ contribute. The energy change $\Delta E_{ij}$ can thus be computed in $O(1)$ time per attempt, independently of $N$, from the Verlet neighbor list maintained by the MD engine
\begin{equation}
\begin{split}
\Delta E_{ij} = {}& \sum_{k \in \mathcal{N}(i),\, k \neq j}
  \left[u_{p_j p_k}(r_{ik}) - u_{p_i p_k}(r_{ik})\right] \\
&+ \sum_{k \in \mathcal{N}(j),\, k \neq i}
  \left[u_{p_i p_k}(r_{jk}) - u_{p_j p_k}(r_{jk})\right],
\end{split}
\label{eq:deltaE}
\end{equation}
where $\mathcal{N}(i)$ denotes the particles within interacting range of particle $i$ and $u_{ab}(r)$ is the pair potential between particle types $a$ and $b$ at distance $r$. The direct $i$--$j$ interaction is excluded because $u_{p_ip_j}=u_{p_jp_i}$ is unchanged by the swap. A full neighbor list is used, i.e., the $i$--$k$ interaction is present in the neighbor lists of both particles $i$ and $k$. Furthermore, since interaction ranges depend on the particle types, neighbor lists are built with the largest cutoff that a particle can acquire through a swap. This means that particle swaps will not invalidate the neighbor lists, and the whole swap part of the algorithm can be performed without updating the neighbor lists. 

Each swap attempt depends on the configuration produced by all previous ones, so a swap block is intrinsically sequential. At low temperatures, however, the acceptance rate of the ternary model studied here, see Ref.~\cite{parmar2020ultrastable}, drops to about $10^{-5}$ (Fig.~\ref{fig:swap_divider_5080}), so that a majority of attempts leave the configuration unchanged. We exploit this with parallel pre-fetching~\cite{brockwell2006parallel,hatch2020parallel}, illustrated in Fig.~\ref{fig:schematic_view_prefetching}. 

A swap block is performed as a succession of \emph{rounds}. In each round, $M$ trial swaps, indexed by $t \in \{0,\dots,M-1\}$, are evaluated concurrently, on separate threads, from the current configuration. Each thread $t$ independently:
\begin{enumerate}
    \item Draws a random pair $(i_t, j_t)$ of swappable particles as described above. 
    \item Computes $\Delta E_{i_tj_t}$ from Eq.~\eqref{eq:deltaE} without modifying the configuration, so that the $M$ trials are independent of each other.
    \item Applies the Metropolis criterion, Eq.~\eqref{eq:metropolis}. If the swap is accepted, it writes $t$ into a shared variable $w$, initialized to $M$ at the start of each round, using an atomic minimum. 
\end{enumerate}
At the end of the round, threads are synchronized, and $w^\ast$ is the lowest-index accepted attempt, or $w^\ast=M$ if none was accepted. If $w^\ast<M$, the lowest-index accepted swap attempt $p_{i_{w^\ast}} \leftrightarrow p_{j_{w^\ast}}$ is applied to the shared configuration, and the threads $t>w^\ast$ are discarded. The round is recorded as having consumed $w^\ast + 1$ sequential swap attempts, \textit{i.e.} the number of attempts that a serial chain would have needed to reach the same outcome. If no thread was accepted $w^\ast = M$, the configuration is left unchanged and the round is recorded as having consumed $M$ attempts. Rounds are repeated until $N_\mathrm{attempts}$ attempts have been counted. In the last round, only the first $R$ trials are considered, where $R$ is the number of remaining attempts. 

This procedure is equivalent to the serial Markov chain. In a serial implementation, trials $0,\dots,w^\ast-1$ would have been rejected from the current configuration and trial $w^\ast$ accepted, whereas trials $t>w^\ast$ would have been proposed from the updated configuration, which is why they must be discarded. The sequence of configurations and the number of attempts therefore have exactly the same statistics as in the serial algorithm, for any $M$: pre-fetching changes how the work is distributed across hardware, not the sampled distribution. The attempt counting also guarantees that measured acceptance rates are those of the serial algorithm.

\section{GPU implementation}
\label{sec:GPU}

The algorithm can be implemented using multi-threading on CPUs or on GPUs. Here we focus on GPUs. Our implementation is included as a \texttt{runtime-action} \textit{i.e.,} an operation executed at regular intervals during the MD integration, in the open-source software for GPU-accelerated Molecular Dynamics simulations \texttt{gamdpy}~\cite{gamdpy}. 
This software is written entirely in Python, utilizing the \texttt{Numba} Python package~\cite{lam2015numba} to perform just-in-time (JIT) compilation to the GPU via the NVIDIA CUDA programming model~\cite{nickolls2008scalable}.

Computations on a GPU are performed by the CPU calling so-called \emph{kernels}, which are functions executed on the GPU. Each kernel launch carries a fixed overhead, so for good performance each kernel must perform a substantial amount of computation. Our implementation thus builds and compiles a single kernel that performs the MD steps requested by the user and, at the prescribed intervals, the swap Monte Carlo blocks. As a consequence, selecting the first accepted trial and counting the attempts (Sec.~\ref{sec:methods}) must be done entirely in the kernel running on the GPU, without any communication with the CPU. 


Synchronization is essential to the correctness of any parallel computation. In MD, for instance, the forces on all particles must be calculated before velocities and positions are updated. Parallel pre-fetching also requires synchronization: all trials of a round must be evaluated before the lowest accepted index $w^\ast$ is determined, and the selected swap must be applied before the next round starts. Rather than launching a new kernel for each of these phases, we use grid-wise synchronization using CUDA Cooperative Groups~\cite{harris2017cooperative}. 

Each thread maintains its own stream of pseudo-random numbers (xoroshiro128+ generator~\cite{blackman2021scrambled}), seeded once per simulation. 
The lowest accepted index $w^\ast$ is determined using the CUDA operation \texttt{atomicMin}\cite{nickolls2008scalable}, which allows multiple threads to update a single 32-bit integer while ensuring that only the smallest value is retained. The operation is atomic, meaning that each update is performed indivisibly, preventing interference between simultaneous updates by different threads. Thus, after all threads have completed their updates, $w^\ast$ contains the lowest accepted index. 

How the computational work is distributed over threads running on the physical cores on the GPU is important for performance. In the CUDA programming model, threads are organized in thread blocks, where each thread block is executed on a so-called streaming multiprocessor (SM). In \texttt{gamdpy}, two parameters control how computations are distributed:

\begin{itemize}
    \item \texttt{pb}: particles per thread block, \textit{i.e.}, the number of particles for which a thread block computes their forces. 
    \item \texttt{tp}: threads per particle. The neighbors of each particle are split among \texttt{tp} threads, each computing part of the force, and the \texttt{tp} contributions are summed up to obtain the total force on a particle. Using
    $\texttt{tp}>1$ is essential to achieve good performance at small system sizes: Otherwise there would be too few threads to keep the GPU busy\cite{bailey2017rumd}.  
\end{itemize}

\texttt{gamdpy} assigns default values to 
\texttt{pb} and \texttt{tp} by a heuristic algorithm that takes into account the number of particles and the properties of the GPU. The software has an auto-tuner that can optimize these and a few other parameters. For simplicity, we use the default values in this paper. 

A kernel uses the same number of blocks and threads per block throughout. Since the swap MC attempts are compiled into the same kernel as the MD, they must use the same number of threads per thread block, $\texttt{pb}\cdot\texttt{tp}$. We distribute the trial swaps over this layout with a new parameter, the swap-divider \texttt{sd}. In particular, \texttt{pb} must be divisible by \texttt{sd}, and: 

\begin{itemize}
    \item \texttt{pb/sd} is the number of swap attempts evaluated by a thread block. 
    \item \texttt{tp*sd} is the number of threads used to calculate the energy increase Eq.~\eqref{eq:deltaE} induced by a swap attempt. The \texttt{tp*sd} contributions are summed with an atomic addition, after which a single thread applies the Metropolis criterion.  
\end{itemize}

Thus, whereas Sec.~\ref{sec:methods} describes each trial as handled by a single thread for simplicity, in practice it is evaluated jointly by $\texttt{tp}\cdot\texttt{sd}$ threads. To simulate $N$ particles, the number of thread blocks is, rounded up to nearest integer, $\lceil N/\texttt{pb}\rceil$. The number of swap MC attempts per round, $M$, is thus given by
\begin{equation}
M=\lceil N/\texttt{pb}\rceil\cdot\texttt{pb}/\texttt{sd}\gtrsim N/\texttt{sd}.
\end{equation}

Since the pre-fetching procedure discards all but the lowest-index accepted trial in each round and never applies a rejected move, detailed balance with respect to Eq.~\eqref{eq:metropolis} is preserved exactly, independent of $M$; the batch size affects only computational efficiency, not the sampled equilibrium distribution. 

For example, for $N=4008$ particles on an RTX~5080, \texttt{gamdpy} chooses $\texttt{pb}=16$ and $\texttt{tp}=6$ (Sec.~\ref{sec:Performance}), i.e., $251$ blocks of $96$ threads. With $\texttt{sd}=1$, a round contains $M=4016$
trials, each evaluated by $6$ threads; with $\texttt{sd}=16$, it contains $M=251$ trials, each evaluated by $96$ threads. The choice of \texttt{sd} is thus a trade-off. A small \texttt{sd} gives many trials per round, which pays off when acceptance is low. A large \texttt{sd} gives fewer trials, each evaluated faster, which is preferable when acceptance is high, since trials beyond the first accepted one are discarded. We analyze this trade-off in Sec.~\ref{sec:Performance}. 

\section{Validation}
\label{sec:Validation}

\begin{figure}
    \centering
    \includegraphics[width=\linewidth]{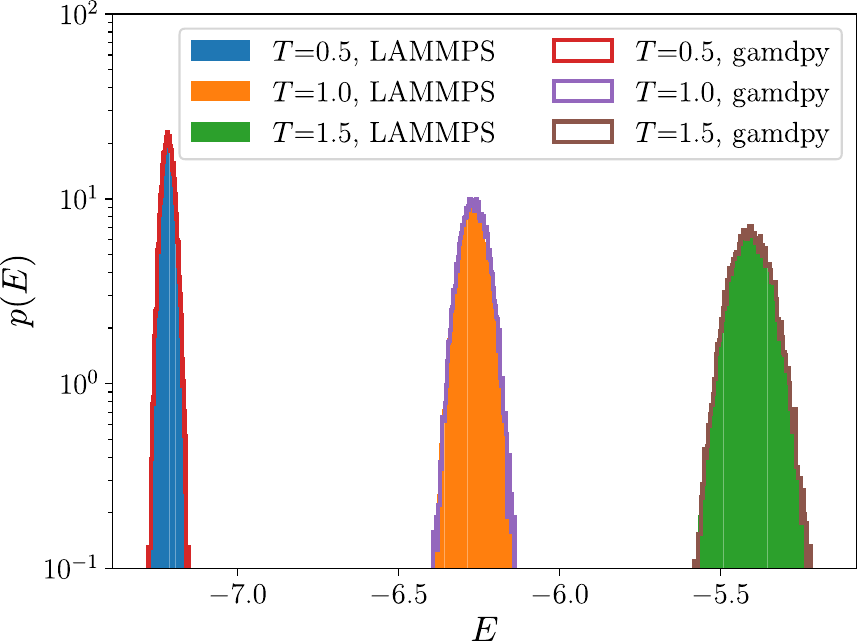}
    \caption{Distribution of the potential energy for the LAMMPS and gamdpy simulations}
    \label{fig:potentialenergy}
\end{figure}

\begin{figure*}
    \centering
    \includegraphics[width=\linewidth]{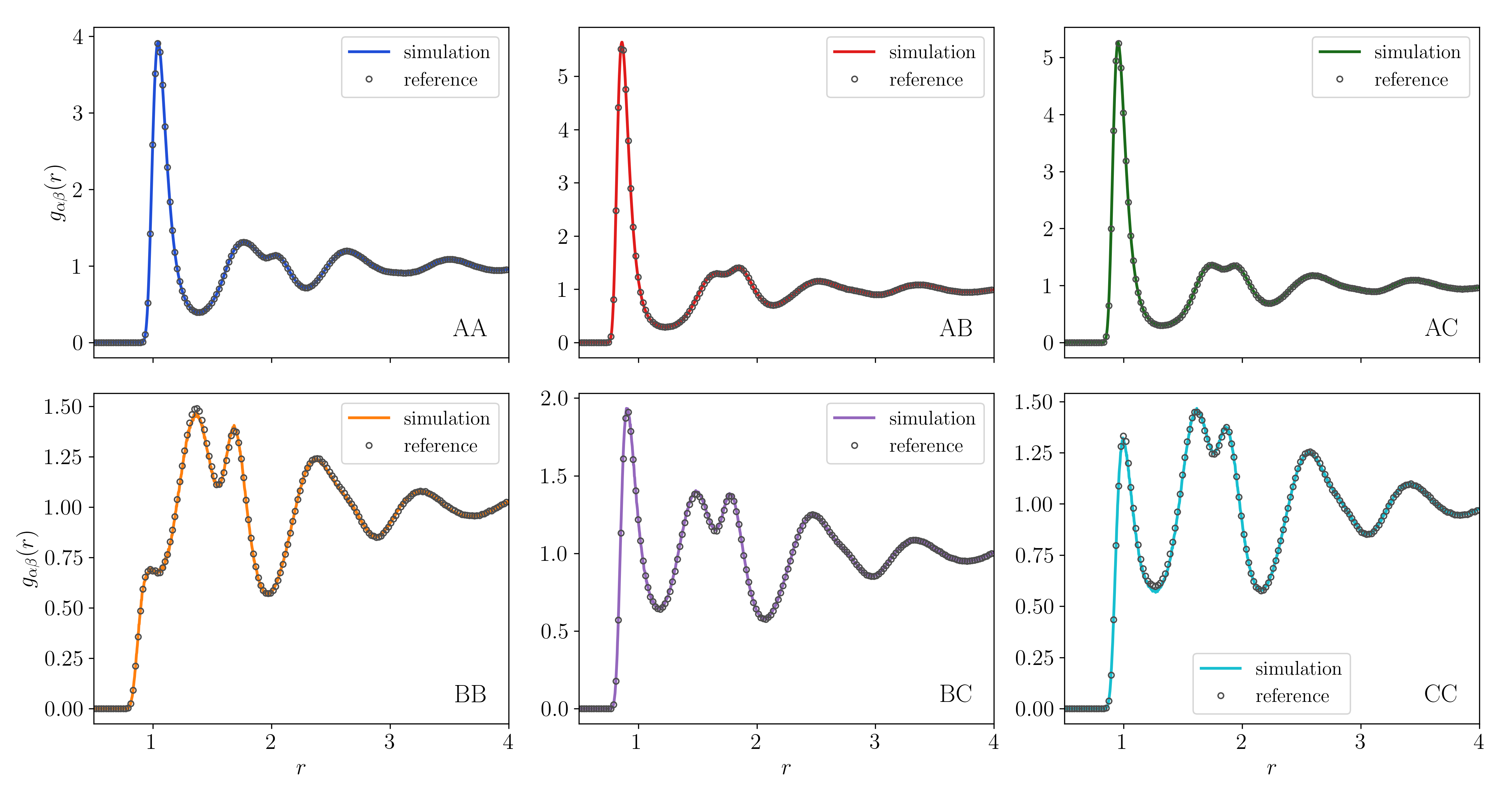}
    \caption{Comparison of the radial distribution functions obtained with our code and those reported in Ref.~\cite{schroder2026dynamics} for the ternary Lennard-Jones system at $T=0.652$. }
    \label{fig:ternary_RDF}
\end{figure*}

The algorithm and implementation were validated against a setup previously studied in the literature: the ternary Lennard-Jones fluid introduced in Ref.~\cite{parmar2020ultrastable}. This system was chosen because it is well studied,  and features very low acceptance rates. The details of the interaction potentials and simulation parameters are given in Ref.~\cite{schroder2026dynamics}. 
The number density is $1.35$. The hybrid MC/MD algorithm was run with MD blocks of duration $t_\mathrm{MD} = 0.04$ ($n_\mathrm{step}=10$ MD steps with timestep $dt = 0.004$), and MC blocks containing $N_\mathrm{swap}=2N$ swap attempts. 

We performed two complementary tests, each sensitive to a different aspect of the sampled distribution.

First, we compared the equilibrium distribution of potential energy, $p(E)$, generated by our GPU implementation against an equivalent simulation performed with the well-established MD/MC package LAMMPS, using its atom/swap fix~\cite{sadigh2012scalable} as the reference swap-MC implementation. This comparison was carried out at three temperatures, $T = 0.5$, $1.0$, and $1.5$. Because $p(E)$ is a direct fingerprint of the equilibrium ensemble being sampled, any systematic bias introduced by the pre-fetching reconstruction — for instance, an incorrect handling of the acceptance threshold, or a failure to fully discard rejected trials — would be expected to manifest as a shift in the mean or a distortion in the shape of this distribution relative to the LAMMPS reference. As shown in Fig. \ref{fig:potentialenergy}, the distributions obtained with the two methods overlap closely at all three temperatures, with no discernible shift in peak position or width. This agreement provides a first, global indication that our implementation correctly reproduces the expected thermodynamic behavior of the ternary system across the temperature range studied.

Second, as a more spatially resolved test, we computed the partial radial distribution functions $g_{\alpha\beta}(r)$ 
at temperature $T = 0.652$.
Unlike the single-number comparison offered by $p(E)$, the RDFs probe the detailed local packing and correlation structure between particle types, and are therefore a considerably more exacting test of whether the correct configurational ensemble is being sampled. As shown in Fig. \ref{fig:ternary_RDF}, the results obtained with our method align well with previously published reference data~\cite{schroder2026dynamics} across all six partial RDFs, reproducing both the position and relative height of the nearest-neighbor peaks.

Taken together, the agreement observed in both the potential-energy distributions (a bulk thermodynamic quantity) and the radial distribution functions (a detailed structural quantity, resolved by particle-type pair) provides strong and complementary evidence for the correctness and reliability of our implementation: the former confirms that the overall ensemble is sampled correctly on average, while the latter confirms that this agreement holds at the level of local structural correlations between individual particle-type pairs, which are precisely the correlations that swap moves are designed to equilibrate efficiently. Having established this correctness, we turn in the following section to analyze the performance, and compare it to two conventional CPU implementations.

\section{Analysis of performance}
\label{sec:Performance}

\subsection{Influence of the swap divider parameter}

\begin{figure}[t!]
\centering
    \includegraphics[width = \linewidth]{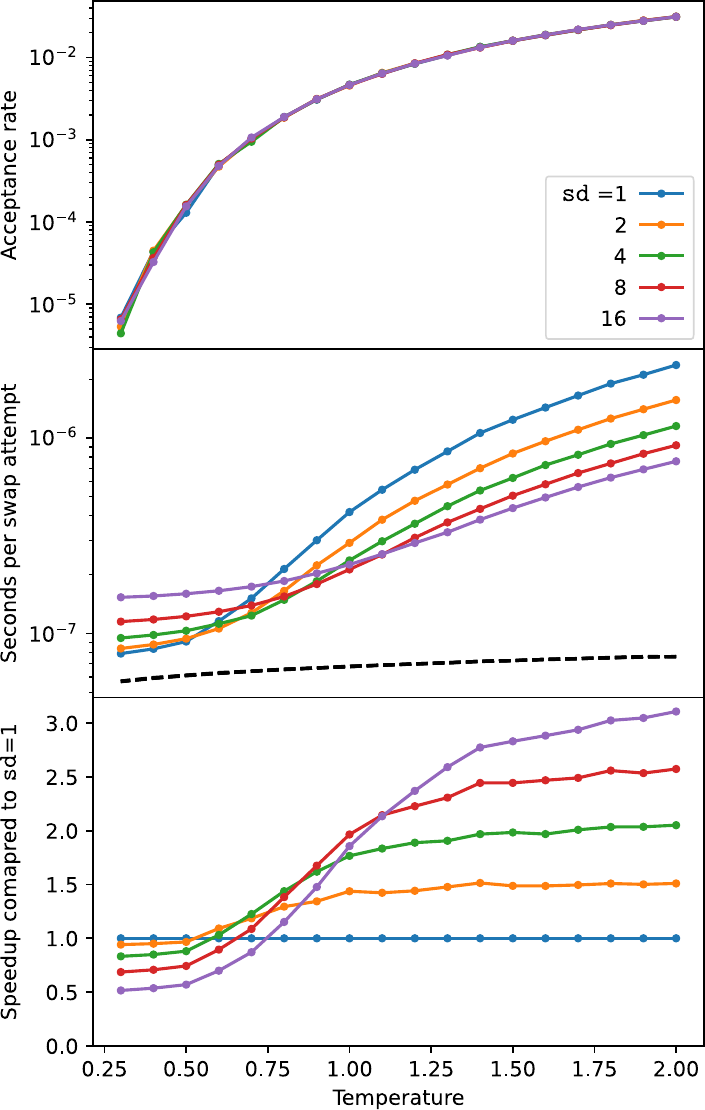}
    \caption{Effect of the swap-divider \texttt{sd} on Rtx5080 GPU as function of temperature for the ternary mixture. Upper panel: Acceptance rate of attempted particle swaps. Middle panel: Run time for simulations divided by the number of swap attempts. Dashed lines: Counting only the MD part of the simulation in the timing. Lower panel: Speed-up relative to \texttt{sd=1}. The number of particles per thread block is $\texttt{pb}=16$, and $\texttt{tp}=6$ threads per particle. The system size is $N=4008$.
    }
    \label{fig:swap_divider_5080}
\end{figure}

\begin{figure}[t!]
\centering
    \includegraphics[width = \linewidth]{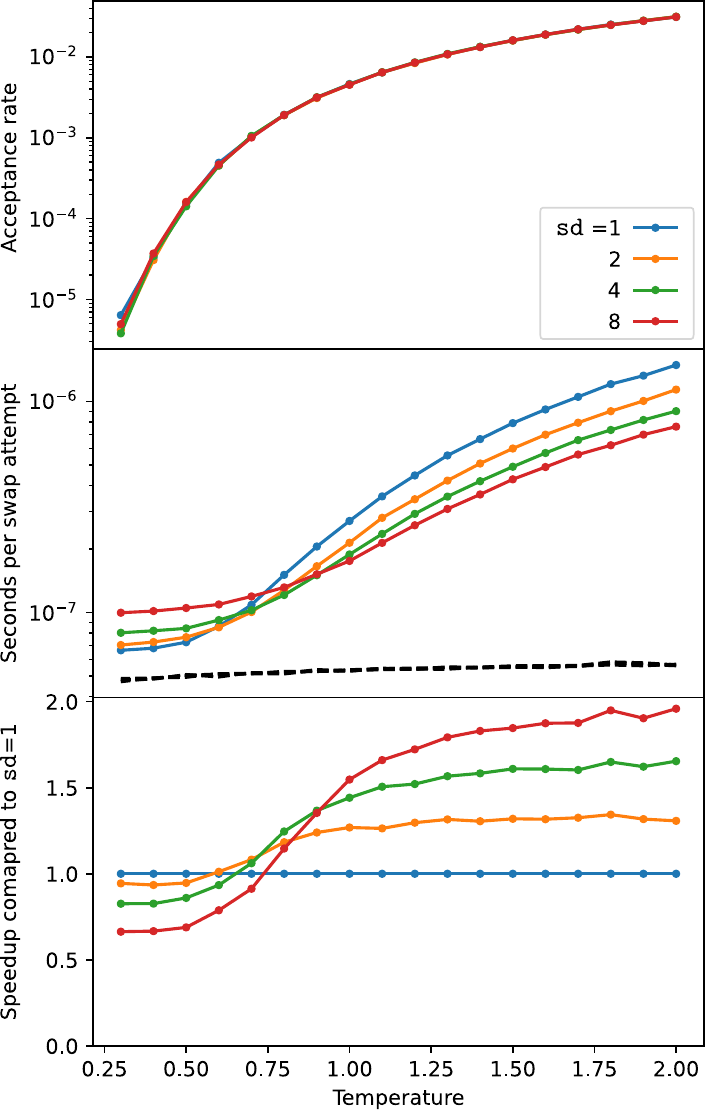}
    \caption{Same as Fig.~\ref{fig:swap_divider_5080}, except the simulations are run on Rtx4090 GPU. On this machine, \texttt{gamdpy} opts for $\texttt{pb}=8$ particles per thread block and $\texttt{tp}=12$ threads per particle.}
    \label{fig:swap_divider_4090}
\end{figure}

We first investigate the effect of the swap divider parameter \texttt{sd}, which determines how the computation relative to swap attempts is distributed, on the performance of the implementation. Fig.~\ref{fig:swap_divider_5080} presents the results for simulations run on a Nvidia Rtx 5080 GPU card, for different values of \texttt{sd}. The simulated model is the ternary mixture with $N=4008$ particles. For this system size and this GPU, \texttt{gampdy} chooses \texttt{pb=16} and \texttt{tp=6}. 

The upper panel shows the acceptance rate of particle swaps as a function of temperature, for different values of \texttt{sd}. As expected, the acceptance rate decreases with temperature. We confirm that the acceptance rate is independent of \texttt{sd}, as required. The swap divider only changes how computations are distributed on the GPU, not which computations are done. 

The middle panel of Fig.~\ref{fig:swap_divider_5080} shows the runtime in seconds of a simulation divided by the number of swap attempts performed. As acceptance decreases with temperature, the number of swap attempts per round increases (more attempts are needed before one is accepted). The average time taken per swap attempt thus decreases with temperature. Higher values of swap divider are beneficial at high temperature, where acceptance is higher, and the optimal number of parallel swap attempts is low. Conversely, at low temperature acceptance is low, and the optimal swap divider parameter is \texttt{sd=1}, \textit{i.e.} a large number $M$ of parallel attempts. 

The lower panel show the speed-up for a given value of \texttt{sd} relative to \texttt{sd=1}. At low temperatures, and thus low acceptance rates, \texttt{sd=1} is indeed optimal, whereas at high temperatures and acceptance rates the optimal \texttt{sd} is the maximum allowed value, i.e. \texttt{sd=pb}. As we will show later, for the current model equilibration by swap MC is mostly relevant for the lower end of the temperature range studied ($T\lesssim 0.8$): this is the temperature range where the normal MD dynamics starts getting slow, and where swap MC speeds up the equilibration significantly. The reason we include the higher temperatures in the analysis here, is as a proxy for other models with higher acceptance rates.

Fig.~\ref{fig:swap_divider_4090} reports the same analysis as discussed above, but for a Nvidia Rtx 4090 GPU card, which is a generation older but slightly faster card compared to the Rtx 5080. The qualitative conclusion are the same for two cards, the main difference being that the speed-up that can be achieved at high acceptance rates is less for the Rtx 4090 GPU than for the Rtx 5080. 

As we have seen, the optimal \texttt{sd} depends strongly on the acceptance rates. For small acceptance rates \texttt{sd=1} is optimal, while at large acceptance rates \texttt{sd=pb} is optimal. What constitutes `small' and `large' in this context depends on the model simulated and the GPU card used. From our experience, we find empirically that a good general choice for \texttt{sd} is such that $N/\texttt{sd}\approx 1000$. We use this choice throughout. 

\subsection{Performance relative to serial implementations of swap MC blocks}

To benchmark the performance of our implementation, we compared \texttt{gamdpy} against two equivalent simulations performed with LAMMPS. All \texttt{gamdpy} simulations were carried out on a single Nvidia GeForce RTX 4090 GPU, while the LAMMPS simulations were run on a single core on an AMD EPYC 7702 64-core processor (x86\_64 architecture, 256 CPUs total). Parallel runs with 128 CPUs give very similar runtimes, confirming that the timings are dominated by the sequential particle-swap algorithm. 

For the LAMMPS simulation, we first employed the \texttt{atom/swap} fix which is part of the aofficial LAMMPS package~\cite{sadigh2012scalable}. 
Additionally, we benchmark our simulations against a separate implementation of the swap-algorithm in LAMMPS first described in Ref.~\cite{berthier2019efficient}. 
\begin{figure}[t!]
    \centering
    \includegraphics[width=\linewidth]{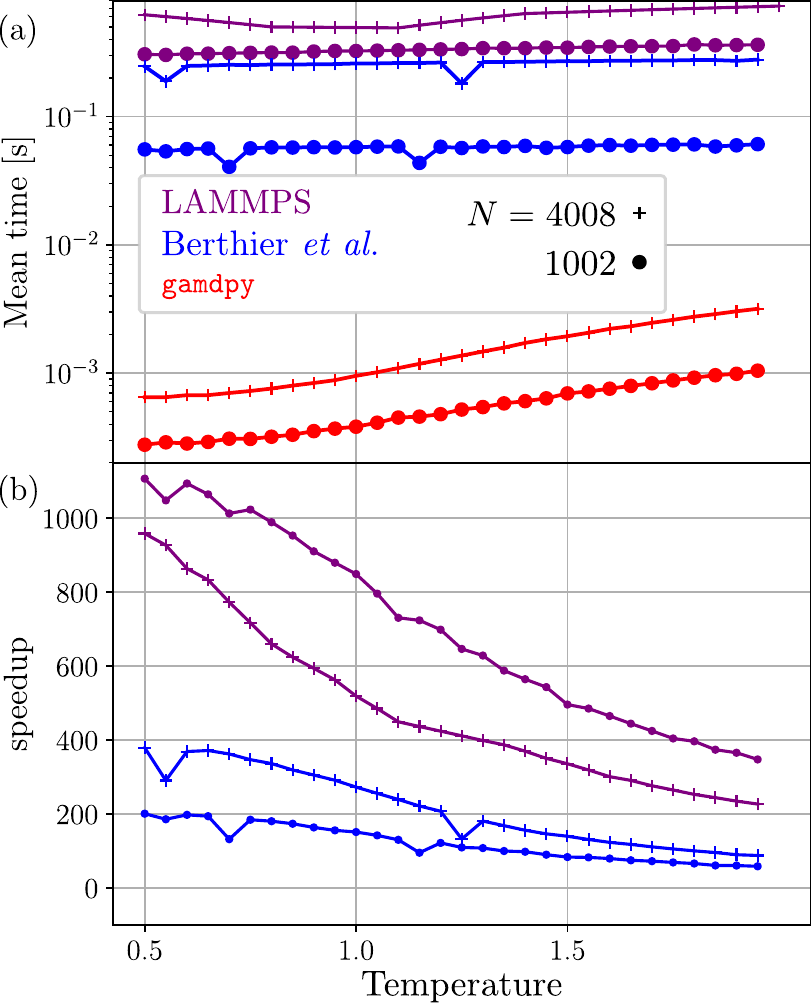}
    \caption{(a) Mean wall-clock times to run a MD block (10 MD steps) followed by a swap MC block ($2N$ swap attempts), for the \texttt{gamdpy} code and two LAMMPS implementations. Simulations of the ternary model with $N=1002$ (dots) and $N=4008$ (crosses) particles. Purple lines correspond to the official \texttt{fix}-implementation, blue lines to the implementation of Berthier \textit{et. al}~\cite{berthier2019efficient}, and red lines to our pre-fetching implementation in \texttt{gamdpy}. (b) Speedup offered by our \texttt{gamdpy} code compared the two LAMMPS implementations. }
    \label{fig:lammps_comparison}
\end{figure}

\begin{figure}[t!]
\centering
    \includegraphics[width = \linewidth]{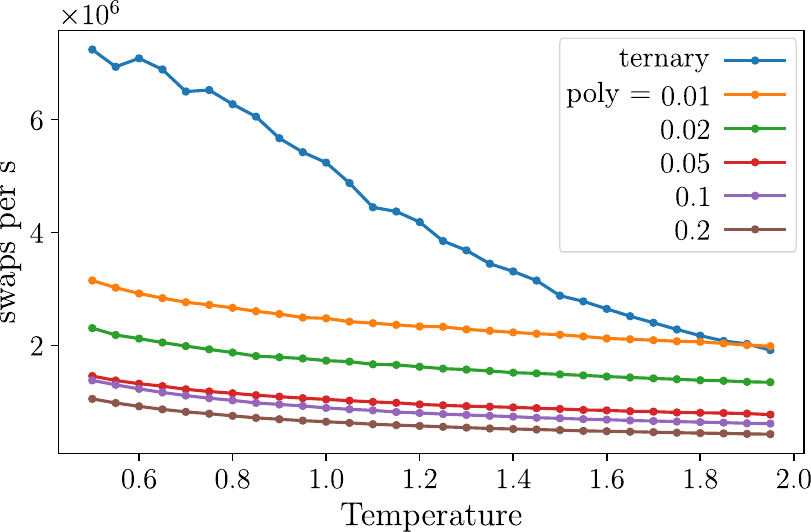}
    \caption{Mean number of swaps per second for different systems in relation to the temperature.  We report values for the ternary model, and continuously polydisperse model with polydispersity increasing (top to bottom). Note that this is the inverse quantity of the one shown in figure \ref{fig:swap_divider_4090}. }
    \label{fig:walltimes_gpu}
\end{figure}

\begin{figure}[t!]
    \centering
    \includegraphics[width=\linewidth]{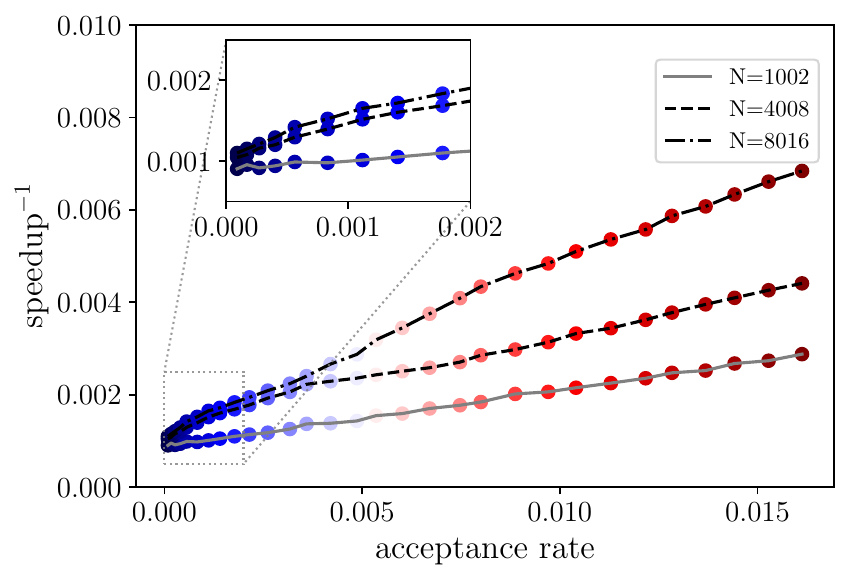}
    \caption{Inverse speedup (our simulations compared to \texttt{LAMMPS}-simulations) against acceptance rate. Colors represent the temperature (darkblue: $T=0.5$, red: $T=2.0$). }
    \label{fig:acceptancerate}
\end{figure}

Figure~\ref{fig:lammps_comparison} presents the corresponding wall-clock times for LAMMPS simulations of the ternary system, allowing for a direct comparison between the three implementations. The wall-clock time is defined as the average time needed to perform one MD block followed by one swap MC block. Here, we run $10$ MD steps, followed by $2 N$ swap MC attempts. As anticipated, both LAMMPS runtime shows a much weaker dependence on temperature than the \texttt{gamdpy} implementation. This is consistent with the underlying algorithmic difference between the two approaches: because LAMMPS implementations do not make use of the pre-fetching along the Markov chain, their runtimes are comparatively insensitive to the acceptance rate. In contrast, \texttt{gamdpy}'s runtime is, by construction, tied directly to acceptance rates, which decrease with temperature. 

The lower panel of Figure~\ref{fig:lammps_comparison} shows the resulting speedup of \texttt{gamdpy} relative to the two different LAMMPS implementations as a function of temperature. The speedup grows rapidly as temperature decreases, reaching a factor of up to $1000$ at the lowest temperature investigated, using the official code. For the better implementation by Ref.~\cite{berthier2019efficient}, the speedup at the lowest temperature is approximately 400. This gain underscores the practical advantage of the GPU-accelerated approach presented in this work, particularly for simulations in the low-temperature regime, where equilibration is otherwise most computationally demanding and where access to well-equilibrated configurations is scientifically most valuable.

Figure~\ref{fig:walltimes_gpu} shows the number of swap attempts per second for the ternary mixture and the continuously polydisperse system, evaluated at several polydispersities (the details of the model can be found in \cite{ninarello2017models}). For all the different models, the swap attempts become more efficient at lower temperatures. This trend is readily understood in terms of the decreasing acceptance rate at low temperature, which makes the parallelization used in the pre-fetching method more efficient: as fewer attempts are accepted per unit of sequential progress, a larger fraction of the total work can be absorbed into the parallel proposal-and-evaluation phase of each round rather than the serial reconstruction phase, so that the GPU's thread throughput is exploited more fully precisely in the regime where conventional serial implementations struggle most. The highest efficiency is obtained in the ternary model, characterized by very low acceptance rates (Fig.~\ref{fig:swap_divider_5080}). The data for the continuously polydisperse model follows the same trend, albeit with a milder gain at low temperature. In continuously polydisperse systems, disparities between particles are smaller in comparison to the ternary model, hence acceptance rates are higher, with values $\gtrsim 10^{-2}$ reported in Ref.~\cite{ninarello2017models}. The efficiency gain induced by pre-fetching is therefore smaller. We thus focus on the ternary model in the following.\\

\begin{figure}[t!]
    \centering
    \includegraphics[width=\linewidth]{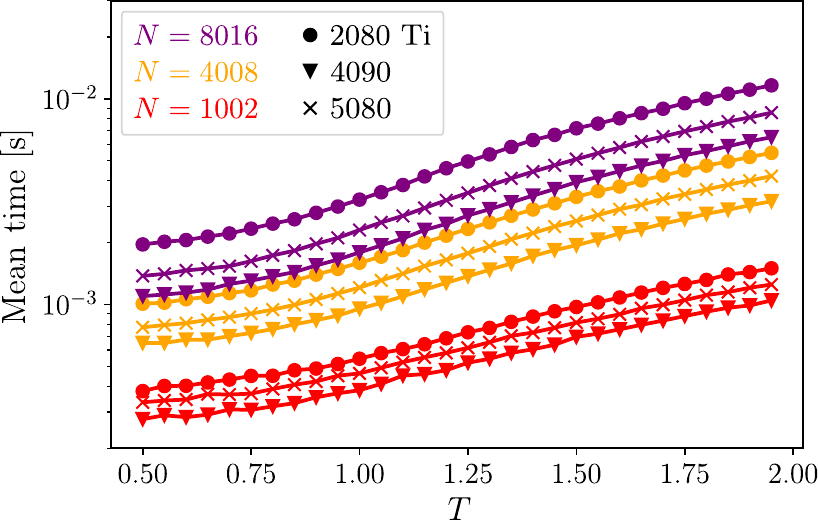}
    \caption{Same as Fig.~\ref{fig:lammps_comparison}(a), compared across different GPUs. For each card, Nvidia GeForce RTX 2080 Ti (circles), Nvidia GeForce RTX 4090 (triangles) and Nvidia GeForce RTX 5080 (crosses), we measured the runtimes for 3 different system sizes: $N=8016$ (purple), $N=4008$ (yellow), $N=1002$ (red). }
    \label{fig:comparison_cards}
\end{figure}

In Figure~\ref{fig:acceptancerate}, we show the inverse speedup as a function of the acceptance rate for the ternary system, with results shown across several system sizes ($N = 1002$, $4008$, and $8016$) and colored by temperature. Plotting the data this way isolates acceptance rate as the controlling variable, independent of temperature or system size individually, and makes clear that it is the acceptance rate itself that governs the efficiency of the pre-fetching scheme. The figure demonstrates that the speedup becomes increasingly pronounced as the acceptance rate decreases. The inverse speedup approaches zero as the acceptance rate falls into the low range characteristic of deeply supercooled states (of order $10^{-5}$ as discussed in Sec.~\ref{sec:intro}). 

Finally, Figure \ref{fig:comparison_cards} compares the mean swap time obtained on three different GPUs (the Nvidia GeForce RTX 2080 Ti, RTX 4090, and RTX 5080) for three system sizes. As expected, the runtime generally increases with system size, reflecting the larger computational workload associated with evaluating swap moves. The figure also shows a clear dependence on the GPU architecture, with the RTX 4090 generally providing the shortest runtimes, while the older RTX 2080 Ti and the RTX 5080 exhibit somewhat longer runtimes. Importantly, the temperature dependence remains visible for all GPUs: the mean swap time decreases as the temperature is lowered, consistent with the lower acceptance rates making the parallel pre-fetching scheme more efficient. 

\section{Discussion}

We developed an efficient hybrid molecular dynamics/particle-swap Monte Carlo (MC) algorithm designed to run on GPUs. It is based on a GPU implementation of the parallel pre-fetching scheme of Ref.~\cite{hatch2020parallel} applied, to our knowledge for the first time, to the swap MC algorithm used in glass-former simulations. Parallel pre-fetching exploits the massive thread parallelism of modern GPUs without altering the underlying Markov chain: as shown in Sec.~\ref{sec:methods}, the reconstructed chain is equivalent to the serial one, and thus satisfies detailed balance, irrespective of the number $M$ of swap attempts evaluated in parallel. Pre-fetching thus only changes how the computational work is distributed across hardware, not the sampled equilibrium distribution.

This gain should be put in perspective. Compared with MD or standard MC, particle swap alone accelerates equilibration by up to about ten orders of magnitude in suitably designed models ~\cite{ninarello2017models,berthier2023modern}. Pre-fetching adds to this gain when swap acceptance rates are very low, as in few-component models at low temperatures~\cite{parmar2020ultrastable,schroder2026dynamics}. In this regime, most attempts are rejected, and this apparent liability is precisely what makes pre-fetching effective. The lower acceptance rate, the more serial attempts are performed per parallel round. For the ternary Lennard--Jones mixture at the lowest temperature studied, our GPU implementation is faster than the state-of-the-art serial CPU implementation of Ref.~\cite{berthier2019efficient} by a factor of about $400$, \textit{i.e.} more than two additional decades, and faster than the LAMMPS \texttt{atom/swap} fix by a factor of about $10^3$. Conversely, in models where swap acceptance rates remain large, such as continuously polydisperse mixtures~\cite{ninarello2017models}, the number of serial attempts per round is bounded by the inverse acceptance rate, and pre-fetching brings a much more modest benefit. 

Several natural extensions follow from this work. From a physical point of view, pre-fetching could make swap practical for models that have so far been set aside because of their low swap acceptance rates, thereby broadening the range of glass-formers that can be equilibrated at low temperature via swap MC methods. From a computational point of view, extending the method to multi-GPU or GPU-cluster settings could allow larger systems and longer time scales to be tackled without sacrificing the single-chain speedups demonstrated here. We leave these directions for future work. Our implementation is publicly available as part of  \texttt{gamdpy}~\cite{gamdpy}, to support their pursuit by the wider community.

\section{Data availability} 
The method we described here can be found as a part of the python-based Molecular Dynamics package \texttt{gamdpy}~\cite{gamdpy}. 

\section{Acknowledgments} 
This work was supported by the Independent Research Fund Denmark through grant no. 5281-00148B. The authors gratefully acknowledge the scientific support and HPC resources provided by the German Aerospace Center (DLR). The HPC system CARO is partially funded by ``Ministry of Science and Culture of Lower Saxony'' and ``Federal Ministry for Economic Affairs and Climate Action''.
L.L. and M.E.T. \ thank the Glass \& Time group for the hospitality during the summer
school during which this project was started.

\bibliography{sample.bib}

\end{document}